\documentclass[%
 reprint, twocolumn,
 amsmath,amssymb,
 aps,
]{revtex4-2}

\usepackage{graphicx}%
\usepackage{dcolumn}%
\usepackage{bm}%
\usepackage{hyperref}%
\usepackage[mathlines]{lineno}%
\usepackage{amsmath}
\usepackage{booktabs}

\begin{document}

\title{Ultra-efficient fiber-to-chip coupler enabled by low-loss mode converters on thin-film lithium niobate}

\author{Luke Qi$^{1,\dagger,*}$}
\author{Devin Dean$^{1,\dagger}$}
\author{Ziyu Wang$^{1}$}
\author{Ethan Rosenfeld$^{1}$}
\author{Taewon Park$^{2}$}
\author{Vinay Baid$^{1}$}
\author{Gitanjali Multani$^{1}$}
\author{Yun Zhao$^{1}$}
\author{Sam Robison$^{1}$}
\author{Yoonjae Chung$^{2}$}
\author{Lavendra Mandyam$^{3}$}
\author{Martin M. Fejer$^{1}$}
\author{Amir Safavi-Naeini$^{1,*}$}

\affiliation{$^1$Department of Applied Physics and Ginzton Laboratory, Stanford University, Stanford, California 94305, USA}

\affiliation{$^{2}$Department of Electrical Engineering and Ginzton Laboratory, Stanford University, Stanford, California 94305, USA}

\affiliation{$^{3}$Nano@Stanford, Stanford University, Stanford, California 94305, USA}

\affiliation{$^{\dagger}$These authors contributed equally to this work.}

\affiliation{$^{*}$lukeqi7,safavi@stanford.edu}

\date{\today}%

\begin{abstract}
Efficient edge couplers require low-loss mode converters to transform between the tightly confined, asymmetric guided optical modes on chip and the larger, symmetric free space or fiber modes off chip. Transforming the modes without much loss, however, is difficult due to tradeoffs between mode mismatch and propagation, as well as the complex design and fabrication space. Here, we embed the mode converter inside a racetrack resonator to separate its loss from the total fiber-to-chip coupling loss, allowing for higher throughput and faster cycle times. We discover that low-loss is possible with a bilayer taper cladded with silicon dioxide, but only after a deep oxide etch. Out of 120 fabricated designs, 22 achieved a fiber-to-chip coupling loss of 0.5 dB or less, showing these mode converters have a large low-loss parameter space. Our optimal design shows a fiber-to-chip coupling efficiency of 91\% (0.4 dB loss per facet).
\end{abstract}

\maketitle

\begin{figure*}[t]
\centering
\includegraphics[width=\linewidth]{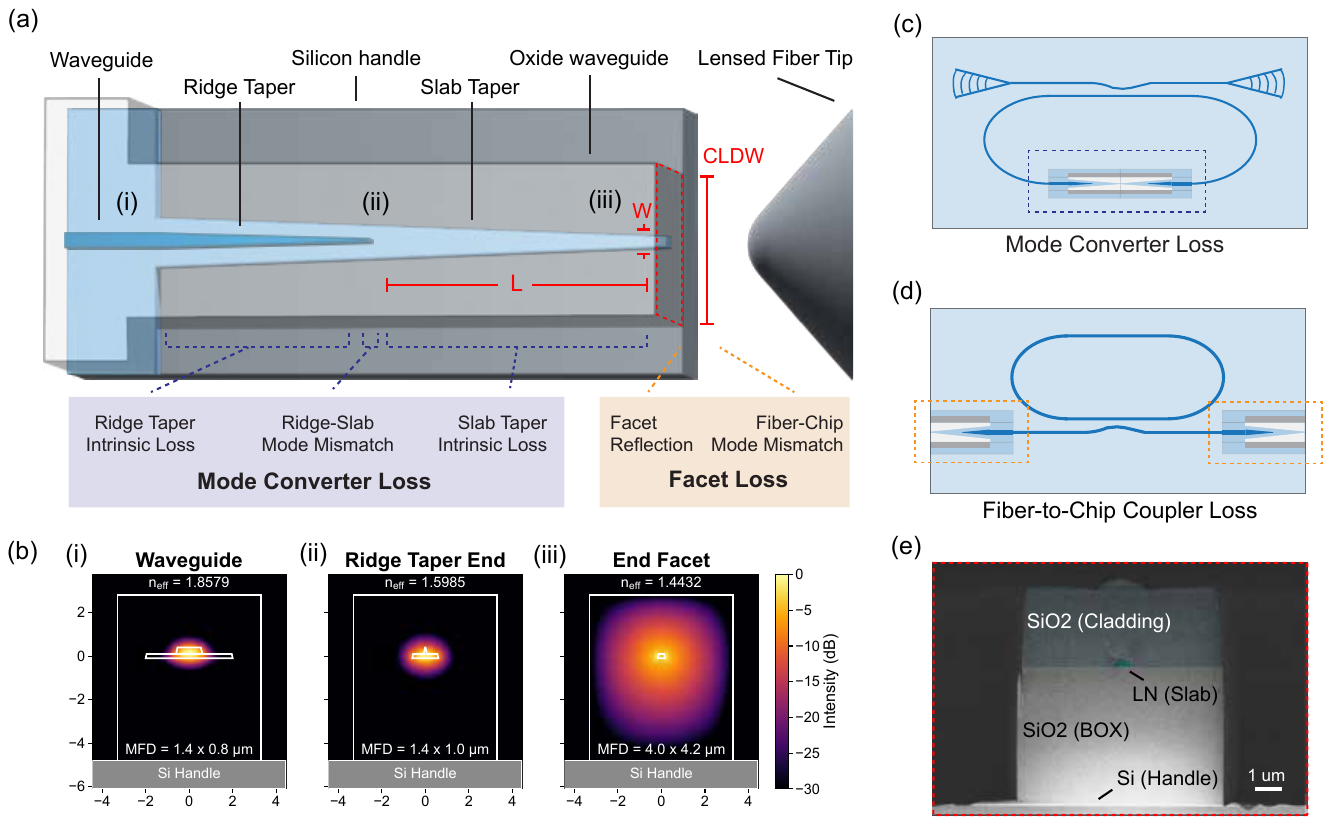}
\caption{Edge coupler design and optimization. (a) Bilayer taper illustration, with loss sources split into mode converter loss and facet loss. (b) Mode profiles at (i) full ridge waveguide (ii) end of the ridge taper (iii) end of the slab taper. (c) Intracavity mode converter loss measurement - two mode converters placed inside an undercoupled racetrack resonator, to probe mode converter loss. (d) Fiber-to-chip coupler transmission measurement, with resonator to probe waveguide loss. (e) SEM of end facet, false colored. }
\label{fig:fig1}
\end{figure*}

\section{Introduction}
\label{sec:sec1}
Coupling light into and out of photonic integrated circuits (PICs) is challenging because of the size difference between $<1~\mu$m$^2$ waveguide modes and the $\sim$10~$\mu$m$^2$ fiber/free-space mode. Low coupling efficiency caused by this mode mismatch, and the intrinsic losses of structures designed to minimize them, directly limits applications like quantum light generation, where photon correlations degrade quickly with loss~\cite{park2024sqz, dean2026practical}, and classical communications, where total loss budgets are limited~\cite{IEEEstd}. 

Grating couplers and edge couplers are two methods for interfacing photonic chips with external optical beams. Grating couplers, which use periodic sub-wavelength structures to scatter light out-of-plane, can be placed throughout the chip and allow for rapid wafer-scale testing, though their use in some other applications is constrained by their relatively narrow operating bandwidths and high polarization sensitivity~\cite{Marchetti:19}. 

Edge couplers, which expand the guided mode and route it to the chip's shoreline, can provide low losses across broad bandwidths. Total edge coupler insertion loss is governed by two main mechanisms: propagation/transition loss through the on-chip mode expander and mode-overlap loss at the end facet. 

The on-chip mode expander typically consists of an inverse tapered waveguide that narrows the core to a tip much smaller than the wavelength of light, thereby reducing the effective index and increasing the mode size~\cite{almeida2003nanotaper, he2019lowloss}. The geometry of the taper tip determines the mode size at the chip's facet. While the width of the taper is readily controlled by lithography, its height is typically controlled by discrete etch steps. In a bilayer taper, two distinct width-tapering stages are cascaded at different etch depths. Additional layered stages reduce the height of the discrete vertical steps and can in principle reduce loss at the step transitions~\cite{liang2022ultralow, cmos2016completely,spotsize2015}. 

As light expands out of the tapered core, the choice of cladding becomes important. Materials with a higher index than silicon dioxide — SiON~\cite{hu2021highefficient}, SiN~\cite{Yu:23}, SU8~\cite{Ying:21} — have been investigated to preferentially pull the mode up and away from the underlying substrate. However, the use of these materials can complicate fabrication workflows as well as limit operating bandwidth, since SiON- or SiN-based approaches often suffer from N-H bond absorption near 1510\ nm~\cite{hu2021highefficient, Maegami:15}. Standard silicon dioxide ($\text{SiO}_2$) overcladdings maintain full compatibility with conventional fabrication flows - most mature photonic processes use $\text{SiO}_2$ fillers between each mask layer. Furthermore, $\text{SiO}_2$ edge couplers have the distinct advantage that the cladding and buried oxide (BOX) layers have the same refractive index, allowing the mode to expand symmetrically upwards and downwards and also reducing the need for growing thicker cladding material to match a larger mode. 

Existing $\text{SiO}_2$-clad TFLN edge couplers have generally been limited to $\sim 1\,\text{dB}$ loss per facet~\cite{liu2022ultrabroadband, he2019lowloss, krasnokutska2019nanostructuring, chen2023lowloss, Liang:23, guo2024polarization, Wang:24, liu2025highefficiency, Ma:25, Zhou:25, Shen:26}. Some of these demonstrations rely on mode converters that expand the mode to the correct size without any lateral confinement; however, these designs are extremely sensitive to parameters like oxide index and core width since they operate near a critical point of transition the mode into the oxide continuum. Leakage through the silicon substrate is another loss mechanism, and Chen et al. achieved 0.3 dB loss per facet for the TE mode using back-side lithography to remove the silicon substrate~\cite{Chen2024}. However, the fabrication to remove the underlying silicon is complex and can lead to reliability issues. 

Here, we demonstrate a $\text{SiO}_2$-clad bilayer edge coupler on thin-film lithium niobate (TFLN) that achieves state-of-the-art coupling - eliminating the need for other cladding materials or more complex designs. We identify and characterize this optimized design by performing a large design-of-experiments parameter sweep - varying taper tip width, taper length, oxide width, and oxide thickness - across 120 total devices. For each design, we fabricate two devices. In the first device type, the bilayer tapers are placed on the edges of the chip to measure total fiber-chip-fiber transmission - the standard configuration. In the second, we embed the bilayer tapers within high-$Q$ racetrack resonators - allowing a direct measure of intrinsic taper loss using sensitive cavity quality factor measurements~\cite{qi2025low, khalatpour2026roughness, Jones:15}. We demonstrate that combining a deep oxide etch, an optimized buried oxide (BOX) thickness, and an engineered $\sim 4\,\mu\text{m}$ mode-field diameter (MFD) allows efficient, broadband coupling to both lensed fibers and ultra-high numerical aperture (UHNA) fibers. 

\begin{figure*}[t]
\centering
\includegraphics[width=\linewidth]{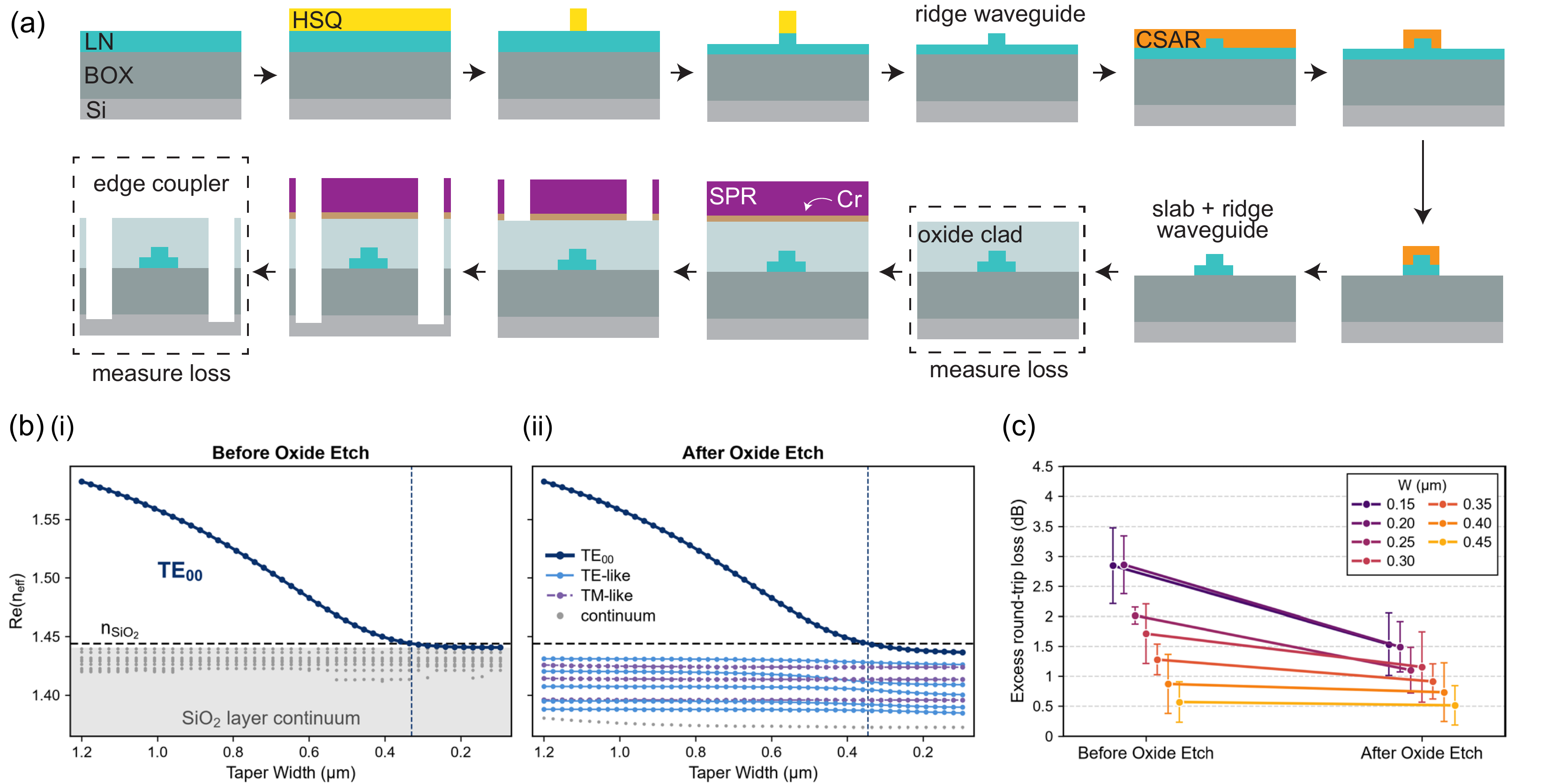}
\caption{Fabrication process and deep oxide etch. (a) Three mask process, HSQ for ridge waveguide, CSAR for slab waveguide, and Cr hardmask for oxide waveguide. (b) Effective index vs width of the slab taper (i) before and (ii) after oxide etch. Dots indicate the eigenmode indices at that taper width. (c) Round trip loss of the embedded mode converter after subtracting out waveguide propagation loss.}
\label{fig:SI_fig1}
\end{figure*}

\section{Mode Converter Design and Optimization}
\label{sec:sec2}

The total edge coupler loss contains two contributions - the mode converter loss and the facet loss, each with their own individual contributions. To probe the intrinsic loss of the mode converter separately from the facet loss, two copies of each design are placed inside a racetrack resonator, tapering down and then immediately tapering back up, illustrated in Fig~\ref{fig:fig1}(c). A grating-coupled bus waveguide is used to measure quality factor and infer loss. Total edge coupler loss is measured via transmission on the device illustrated in Fig~\ref{fig:fig1}(d). The edge coupled waveguide is side-coupled to a standard racetrack to measure waveguide propagation loss and polarization information. 

There are multiple advantages in performing resonant measurements along with transmission measurements to discover and improve edge coupler designs. Transmission measurements provide the total fiber-chip coupling loss which is the ultimate figure of merit, however, they alone offer little insight into which loss source dominates, which is needed to move towards designs with lower loss. In addition, they can only be performed after the fabrication is finished and the chip is diced. Resonant measurements can be done in between fabrication steps since the devices are grating coupled, and reveal the loss of just the mode converter, allowing for faster experimental optimization cycles of designs and processes. The measurements also capture fabrication imperfections that simulations often do not include, such as design shifts from lithography and sidewall roughness.

The mode converter is a two-stage bilayer taper, that has a ridge taper and a slab taper, illustrated in Fig~\ref{fig:fig1}(a). In the ridge taper region, both the ridge and slab narrow linearly. From a previous device, we found the ridge taper with the lowest loss has a length of 100 $\mu$m, ridge tip of 0.005 $\mu$m, and a slab width of 1.2 $\mu$m at the transition. These results are  described in more detail in SI Sec.~\ref{sec:QT09B}. 

\begin{figure*}[t]
\centering
\includegraphics[width=\linewidth]{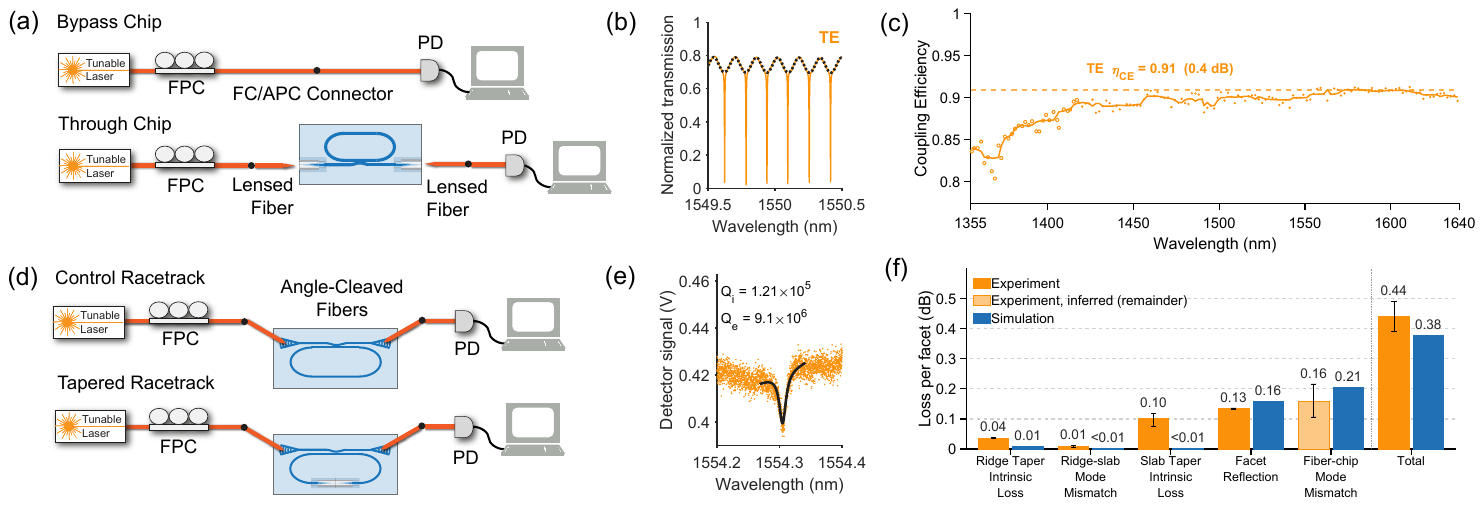}
\caption{Measured results of edge coupler. (a) Transmission measurement setup: bypass-chip and through-chip configurations. (b) Transmission spectrum for one of the better devices, with fitted Fabry-Pérot fringe background in dashed black. (c) Per facet coupling efficiency. Dashed line marks 0.4 dB. (d) Resonant measurement of control racetrack and racetrack with embedded tapers. (e) Resonant spectrum for the same exemplary device, with a Lorentzian fit. (f) Loss breakdown of device.}
\label{fig:fig2}
\end{figure*}

Crucially, the parameters reported throughout this paper are ``drawn'', while the actual devices geometries will systematically differ due to fabrication effects such as critical dimension (CD) bias from lithography. An analysis of CD error between the drawn and fabricated ridge tip width is detailed in SI Sec.~\ref{sec:SEM}. For instance, a drawn tip width of 0.005 $\mu$m after fabrication will not remain 0.005 $\mu$m, as the mask will likely delaminate before it can be that narrow. The rest of the paper uses this same ridge taper design for the entire device sweep and focuses on optimizing the slab taper loss across design and fabrication parameters.

Once the ridge waveguide disappears, confinement by the slab taper takes over and is parameterized by the length $L$, taper tip width $W$, and clad waveguide width $\mathrm{CLDW}$, labeled in red in Fig.~\ref{fig:fig1}(a). For smaller tip widths, one would expect a stronger effect of the high index silicon substrate; to test this possibility two chips were fabricated with identical patterns and fabrication flow, but different BOX thicknesses. Chip A has a 3 $\mu$m BOX layer and is fabricated from a wafer supplied by NanoLN, while chip B has a 4.7 $\mu$m BOX and is fabricated from a wafer supplied by OmedaSemi. A scanning electron microscope (SEM) cross-section of one of the high-efficiency coupler designs ({$W = 0.3$, $L = 150$, $\text{CLDW} = 7$, and $\text{BOX} = 4.7$ $\mu$m}) is shown in Fig~\ref{fig:fig1}(e). Mode profile cross-sections are simulated at various positions along the taper in Fig~\ref{fig:fig1}(b)(i)-(iii). The ridge taper does not change the MFD much between the start and the end (Fig~\ref{fig:fig1}(b)(i) vs (b)(ii)) because the purpose is mainly to transition the mode down into the slab with minimal loss. The slab taper, however, is where the MFD expands the most ((b)(ii) vs (b)(iii)), and careful consideration is needed for the taper design and fabrication.

\section{Edge Coupler Fabrication}
The fabrication of the edge couplers requires three lithography masks, shown in Fig~\ref{fig:SI_fig1}(a). The ridge waveguides are etched in an Ar-ion mill with an HSQ mask patterned with 100 kV electron-beam lithography. 5 $\mu$m squares are also patterned around the bilayer taper region, to be used as local alignment markers for the subsequent slab taper mask. An HF and piranha clean is performed to remove the amorphous LN. Before spinning CSAR 6.013 for the slab taper mask, a thin 50-nm oxide buffer layer is deposited to protect the ridge waveguides. After pattern definition with electron-beam lithography, the oxide buffer layer and remaining 200 nm LN slab are etched in a single Ar-ion mill step. The amorphous LN is cleaned with SC-1 and piranha only; HF is avoided to prevent the BOX from being etched. A thick 3 $\mu$m oxide cladding layer is grown by high-density plasma chemical vapor deposition (HDPCVD) in four steps of 0.75 $\mu$m each, with 8 hours of annealing at 500 C in between each step to remove lossy O-H bonds and remove film stress. 

Finally, the last mask is used to pattern a deep oxide etch. This requires a 200 nm chrome (Cr) hardmask to provide the proper selectivity to etch over 6 $\mu$m of silicon dioxide in an inductively coupled plasma reactive ion etcher (ICP-RIE) with C$_4$F$_8$, O$_2$, Ar chemistry. The anisotropic oxide etch leads to vertical sidewalls and reaches all the way down to the silicon substrate in a single step. A dry chlorine etch in a ICP-RIE etcher transfers the photolithography pattern from SPR220-3 to the Cr hardmask. Facets are stealth diced with a DISCO DFL7340 laser saw.

\subsection{Impact of Deep Oxide Etch}
\label{sec:Qs}
The racetracks with embedded mode converters in Fig~\ref{fig:fig1}(c) allow us to measure the mode converter loss throughout fabrication process. To compare the impact of the deep oxide etch on loss, we measure the racetrack resonance after the two steps in dashed boxes in Fig~\ref{fig:SI_fig1}(a). Converting the quality factor of the resonance to a round trip loss number is explained in more detail in Sec.~\ref{sec:racetrack}. The results of this measurement across various slab taper widths are shown in Fig~\ref{fig:SI_fig1}(c), averaged across the slab taper length sweep to illustrate the width dependence. 

We see that round trip loss decreases after an oxide etch, and is more significant for narrower tip widths below 0.35 $\mu$m. This phenomenon is likely due to the fact that before a deep oxide etch, there is a continuum of oxide modes that can exist with index near the index of oxide, as shown by the gray band in Fig~\ref{fig:SI_fig1}(b)(i). Once the index of the TE00 fundamental mode reaches the index of oxide, it no longer becomes confined and the propagation loss is high. After etching the oxide, the continuum of modes become discrete, and the TE00 mode can stay separate down to narrower widths, Fig~\ref{fig:SI_fig1}(b)(ii). 

The deep oxide etch forms a large rectangular oxide waveguide that confines light from leaking through the sides of the oxide environment. Additionally, this makes the taper designs more robust to imperfect tuning of parameters (eg. width and refractive indices,) since we are no longer operating at a critical point between confined and unconfined modes. 

\section{Measurement results and Loss accounting}
\label{sec:sec3}

\begin{table}[h]
\centering
\caption{Drawn dimensions ($\mu$m) of the optimal edge coupler, with oxide waveguide width CLDW = 7 on a 4.7 BOX.}
\label{tab:coupler_params}
\small
\setlength{\tabcolsep}{5pt}
\begin{tabular}{lccc}
\toprule
Stage & Length & Ridge width & Slab width \\
\midrule
Ridge taper & 100 & $1.2\!\to\!0.005$ & $4\!\to\!1.2$ \\
Slab taper  & 150 & -- & $1.2\!\to\!0.3$ \\
\bottomrule
\end{tabular}
\end{table}

The optimal mode converter design geometry, as drawn, is given in Tab.~\ref{tab:coupler_params}.

\subsection{Fiber-Chip-Fiber Transmission}
A well-calibrated transmission measurement was used to determine fiber-chip coupling efficiency, illustrated in Fig~\ref{fig:fig2}(a). The bypass spectra was taken by sweeping a Santec tunable laser in the L-band, C-band, and E-band. Then, the same laser sweep was performed for each device using lensed fibers with 4 $\mu$m $1/e^2$ spot-size diameters and anti-reflection coatings from OZ Optics. For the optimal designs, we measured 80\% fiber-to-fiber transmission through a 3.7\ mm long TFLN waveguide, normalized to the bypass spectra envelope, plotted in Fig~\ref{fig:fig2}(b). This transmission includes loss contributions from (1) two fiber-chip edge couplers (2) on-chip propagation in the waveguide and (3) two meters of additional optical fiber and an additional FC/APC connector as well as (4) resonant contributions from the on-chip racetrack resonator and the Fabry-Pérot cavity formed by the weak reflections from the uncoated facets. 

We extract the propagation loss of the waveguides by fitting the quality factors of the racetrack resonances, calculating the median round-trip loss, and then multiplying by the length ratio of the facet-to-facet length and the racetrack length. The racetrack width is 300 $\mu$m with a straight section of 2.7\ mm. The quality factor of this racetrack is $8.2 \times 10^5$, giving a propagation loss of $48$ dB/m. Thus, the waveguide propagation loss is extracted to be 0.2 dB for TE00 through the short 3.7\ mm chip and reflection is $R\approx3\%$ for both TE00 and TM00. We de-embed this propagation loss from the edge coupler loss by subtracting it out. Note the propagation loss is very small so this is a small correction. Since we have seen higher Qs in the same racetrack design~\cite{khalatpour2026roughness}, we can use this measured Q as an accurate estimate of waveguide loss. 

The oscillatory transmission background, arising from facet reflections forming a weak Fabry-Pérot cavity, are fit as shown by the dashed black lines in Fig~\ref{fig:fig2}(b) to the model
\begin{align}
T &= \eta_\text{ext}\eta_\text{WG}\eta_\text{EC}^2\frac{1}{1+R^2\eta_2^4\eta_\text{WG}^2-2R\eta_2^2\eta_\text{WG}\cos 2\phi} \label{eq:transmission}\\
\eta_\text{EC} &\equiv (1-R)\eta_1\eta_2 \label{eq:EC}
\end{align}
where $\eta_1$ and $\eta_2$ are the contributions from fiber-chip mode mismatch and taper loss respectively, $\eta_\text{WG}$ is from waveguide propagation, $R$ is the power reflection per facet, $\phi$ is the round trip phase, and $\eta_\text{ext}$ is the external loss from fibers and connectors. Note that $\eta$ refers to power efficiency ($\eta=1$ is lossless). 

The external propagation loss $\eta_\text{ext}$ through the additional fiber and FC/APC connector is measured to be 0.2 dB. We also measure this same device with UHNA-3 fiber spliced to SMF-28 and found 81\% fiber-chip-fiber transmission, described in the SI~\ref{sec:si-UHNA}. This measurement is not sensitive to this external propagation loss because we do not change the number of fiber or FC/APC connectors between the bypass chip and through chip measurements. We perform these measurements with UHNA-3 fibers for many devices and corroborate our ultra-low-loss measurements. 

We perform this characterization across our entire device design sweep. The coupling efficiency and bandwidth of one such device ({$W = 0.3$, $L = 150$, $\text{CLDW} = 7$, and $\text{BOX} = 4.7$ $\mu$m}), with a coupling loss of 0.4 dB per facet (91\% transmission) for TE00 polarization, is plotted in Fig~\ref{fig:fig2}(c). The coupling loss is well below 1.0 dB per facet across the entire 38 THz measured range, limited by our laser scanning range. Solid dots indicate C- and L-band laser scan and open dots are E-band. We repeat this analysis for all designs and identify parameter regimes of high coupling efficiency in Sec~\ref{sec:DOE}.

\begin{figure*}[t]
\centering
\includegraphics[width=\linewidth]{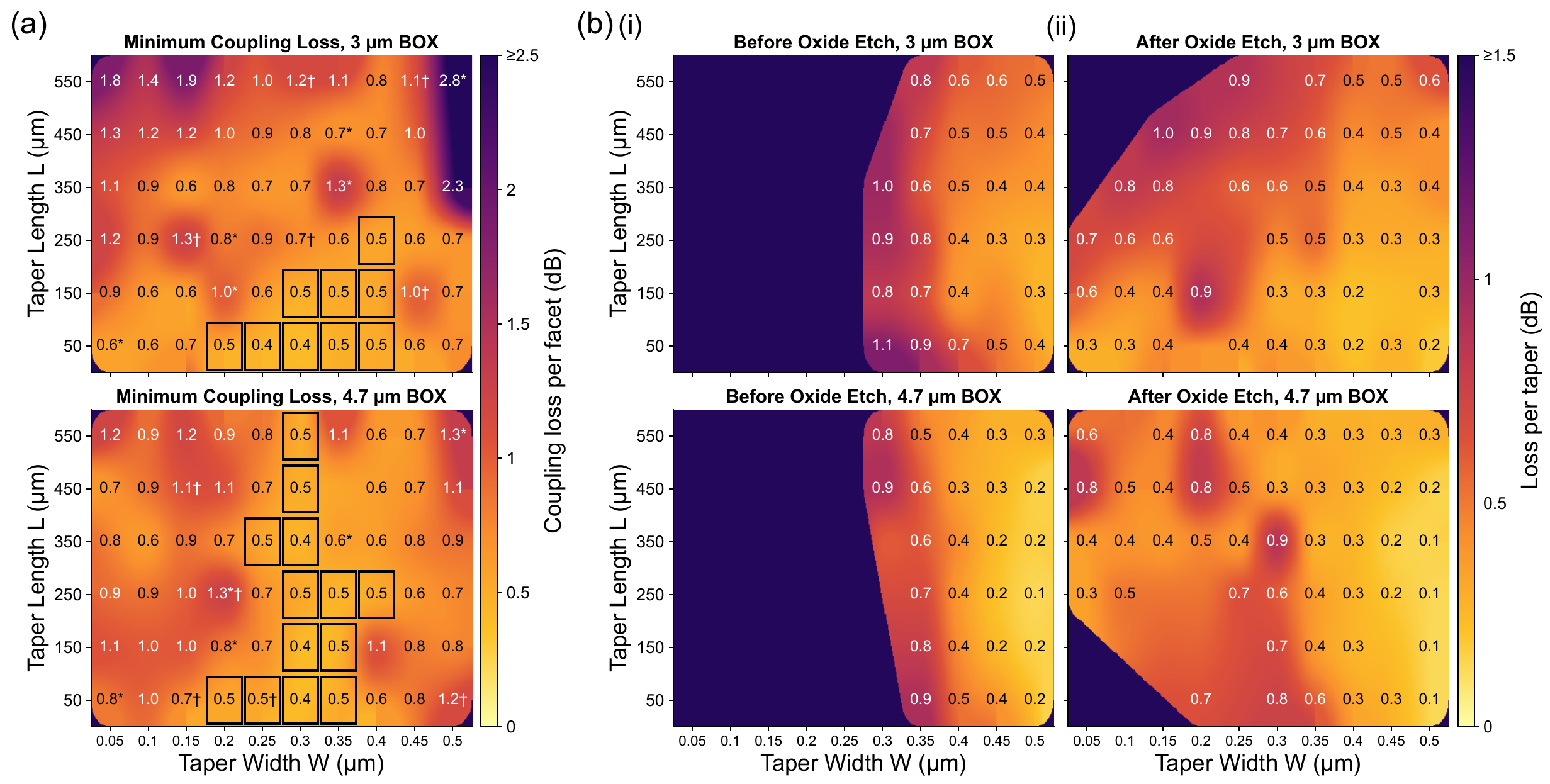}
\caption{Measured results across 120 device sweep. (a) Minimum coupling loss per facet, measured with transmission measurements for 3 $\mu$m and 4.7 $\mu$m BOX. * denotes device at chip edge, $^\dagger$ denotes waveguide propagation loss is not subtracted. (b) Loss through the mode converter measured with resonant Q measurements (i) before and (ii) after oxide etch for 3 $\mu$m and 4.7 $\mu$m BOX.}
\label{fig:fig3}
\end{figure*}

\subsection{Tapered Racetrack Resonance} \label{sec:racetrack}
We extract mode converter loss from resonant measurements by comparing the quality factor of the racetracks with and without embedded bilayer tapers as shown by the measurement scheme in Fig~\ref{fig:fig2}(d). We couple to the racetrack with a $0.7 \%$ power directional coupler to ensure the mode family is very undercoupled and the linewidth is dominated by intrinsic loss of the waveguide and tapers, rather than the extrinsic coupling. To get cleaner spectra, the feed waveguide has a slight taper to reduce back reflections from each grating coupler in order to reduce coupling into higher order modes. A single measured mode and the fitted Lorentzian resonance is shown in Fig~\ref{fig:fig2}(e). Quality factor, $Q_i$ is related to the round trip loss, $\ell$, by
\[
\ell = \frac{2\pi f_0}{f_{\text{FSR}} \cdot Q_i}.
\]
where $f_0$ is the resonance frequency and $f_\text{FSR}$ is the free-spectral range of the mode family.

The control racetracks showed $Q_i = 7.2 \times 10^5$ ($\ell = 0.3$ dB) while the embedded tapered racetrack showed $Q_i = 1.3 \times 10^5$ ($\ell = 1.7$ dB). Note that these racetracks have a width of 200 $\mu$m instead of 300 $\mu$m in the edge-coupled transmission measurements in Fig~\ref{fig:fig2}(a), hence the quality factor is slightly lower. We subtract the two losses and divide by two to arrive at a loss of 0.7 dB per mode converter for this particular device. Crucially, this loss number includes mode mixing from TE00 into higher-order modes, and overestimates the mode converter loss. Sec. \ref{sec:bilayertaper} details the fitting method to separate intrinsic slab taper loss from mode mixing loss. 

This resonant measurement of taper loss was used to find the optimal ridge taper design (taper length, ridge tip width, and slab tip width). The results from a previous chip (SI~\ref{sec:QT09B}) found the lowest loss structures taper the ridge down from {1.2 $\mu$m} to {0.005 $\mu$m} and the slab down from {4 $\mu$m} to {1.2 $\mu$m} over a length of {100 $\mu$m}. The actual fabricated structure most likely had a wider width than 0.005 $\mu$m due to bloating from e-beam lithography, showing the importance of using this resonant measurement to feedback on the actual fabricated device. 

Since the extrinsic quality factor is around 10 million, it becomes difficult to measure resonances with an intrinsic quality factor below 0.1 million, corresponding to about 1.5 dB loss per taper. To measure higher losses, one should either design test resonators with directional couplers with larger extrinsic coupling or instead perform non-resonant transmission measurements. However, the resonant characterization works well for the low-loss devices we are most interested in. 

\begin{figure*}[t]
\centering
\includegraphics[width=\linewidth]{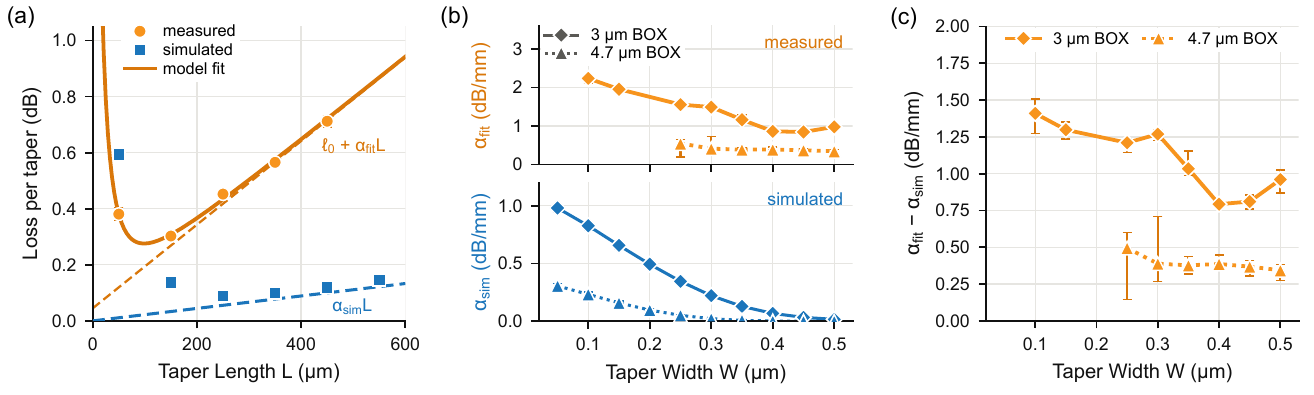}
\caption{Taper propagation loss fitting. (a) Measured and simulated mode converter loss vs taper length for taper width $W = 0.3$ $\mu$m. Phenomenological model fit in solid orange curve. Losses are dominated by mode mixing for shorter lengths, and propagation loss for longer lengths. (b) Fitted propagation loss $\alpha$ over all the taper widths. Simulated $\alpha$ from silicon loss. (c) Excess propagation loss not predicted by simulations.}
\label{fig:fig4}
\end{figure*}

\subsection{Loss Accounting}
The individual loss sources listed in Fig~\ref{fig:fig1}(a) were experimentally determined using both resonant and transmission measurements. See Fig~\ref{fig:fig2}(f) for an example loss breakdown of one device. The ridge-taper intrinsic loss and ridge-slab mode mismatch were measured on a previous chip (SI~\ref{sec:QT09B}) using the same tapered racetrack method. To isolate the slab taper propagation loss from the mode mixing loss, the loss across devices with different taper lengths but the same taper tip width were fitted with a three-term model that phenomenologically accounts for mode-mixing and propagation loss, detailed in Sec. \ref{sec:bilayertaper}. Finally, the total edge coupler loss and facet reflection were determined via transmission measurements. Fiber-chip mode mismatch was inferred as the remaining loss, and in general is difficult to quantify experimentally. Each loss source was simulated via techniques detailed in SI \ref{sec:sims}.

Overall, the experiments show that facet losses are dominant for ultra-high efficiency couplers, around 0.3 dB per facet, while the mode converter loss is around 0.1 dB. This is expected as the mode converter loss was optimized by the resonant loss measurement over the course of multiple fabrication runs. Index matching fluid or anti-reflection coating may reduce the facet reflection (around 0.2 dB) and help coupling efficiency be limited only by fiber-chip mode mismatch (0.2 dB loss from simulation). 

\section{Measurements across all devices} \label{sec:DOE}
This same transmission measurement and analysis shown in Fig~\ref{fig:fig2} was applied to the entire 120 device sweep, with results plotted in Fig~\ref{fig:fig3}(a). The 22 designs that achieve ultra-low coupling loss $\leq 0.5$ dB are enclosed with a black box, marking a large continuous parameter regime. The devices at the outer edges of the chip are noted with an asterisk (*) to indicate the fabricated geometry may differ from the target geometry, as SEM imaging revealed the oxide waveguides at the edge of the chip had much narrower cladding geometries, likely due to non-uniform photoresist spin. Devices labeled with a dagger ($\dagger$) did not have measurable racetrack modes for separating out propagation loss, and therefore any loss due to waveguide propagation was assumed to be from the coupler, giving a conservative estimate of the fiber-chip coupling.

We find that the optimal slab tip widths are between 0.2 and 0.4 $\mu$m. The 4.7 $\mu$m BOX sample had high coupling efficiency even for longer tapers, while the coupler must be kept short for 3 $\mu$m BOX, indicating the tapers on 3 $\mu$m BOX have a higher propagation loss than on 4.7 $\mu$m BOX. This is somewhat surprising as one might expect shorter mode converters to have high loss due to mode mixing. Indeed most other edge coupler papers report longer tapers, while we show here that shorter tapers not only have smaller footprint, but also lower loss.

As mentioned in Sec.~\ref{sec:Qs}, the mode converter loss is high before a deep oxide etch for taper tip widths below 0.3 $\mu$m for both chip A and chip B. Only after an oxide etch do these resonances become measurable, as plotted in Fig~\ref{fig:fig3}(b)(i) and (ii). In both chips, the loss increases as the taper width gets smaller. Intuitively, this is expected as narrower taper width modes have a higher field concentration at the sidewalls. 

After oxide etch, there is still very high mode converter loss in the top left parameter space for the 3 $\mu$m BOX and in the bottom left parameter space for the 4.7 $\mu$m BOX. For the 3 $\mu$m BOX sample, we attribute the higher loss at narrower and longer tapers due to the high index Si substrate underneath the thinner BOX. For the 4.7 $\mu$m BOX sample, we attribute the higher loss at narrower and shorter tapers due to mode mixing, since the thicker BOX supports more modes. Furthermore, there is 4.7 $\mu$m of oxide underneath the taper but only 3 $\mu$m above it, which means the slab taper is placed asymmetrically in the vertical direction. This would allow coupling into odd, asymmetric modes that would otherwise be negligible in the 3 $\mu$m BOX and 3 $\mu$m clad sample.

\section{Mode Converter Propagation Loss}
\label{sec:bilayertaper}

\subsection{Mode Mixing in Linear Tapers}
Mode mixing loss and propagation loss are expected to scale differently with taper length. Propagation loss should increase linearly with length for linear tapers while mode mixing loss should increase with shorter length. 

Coupling between the two local modes occurs when the taper length is shorter than the beat length between the two local modes~\cite{snyder1983optical},
\[ z_b(z) = \frac{\lambda}{n_{\text{eff},0}(z) - n_{\text{eff},j}(z)}\]
where $n_{\text{eff},j}(z)$ is the effective index of mode $j$ at position $z$. When the taper cross-section changes over many beat cycles, the taper is considered adiabatic and the effect of mode mixing is small. 

If the taper is linear with constant slope, the power coupling into other modes scales as $\propto 1/L^2$, where $L$ is the length of the taper. The mode mixing contribution to the total loss can be described with two fitted parameters, $\beta$ and $\gamma$; this term reads as $\beta/(L + \gamma)^2$. When $L=0$, there is an abrupt change in waveguide width, leading to a mode mismatch loss of $\beta/\gamma^2$.

\subsection{Mode Converter Loss Model}
We add the mode mixing term to our total mode converter loss model, which reads as follows,

\[ \ell(L) = \ell_0 + \bar\alpha\,L + \frac{\beta}{(L+\gamma)^2} \]
where the constant $\ell_0$ is everything independent of slab taper length: ridge-taper loss and ridge–slab mismatch. This was measured to be 0.04 dB, shown in Fig~\ref{fig:fig2}(f), and fixed in our model during fitting. $\bar\alpha$ is the local propagation loss (substrate leakage plus scattering) averaged over the start and end taper width. A fit for 3 $\mu$m BOX and width W = 0.3 $\mu$m is shown in Fig~\ref{fig:fig4}(a). From the fit, $\bar\alpha = 1.2$ dB/mm for this taper width. 

The blue squares in Fig~\ref{fig:fig4}(a) shows the expected simulated TE00 loss across the taper-down taper-up structure via FDTD solved by Tidy3D~\cite{tidy3d}. We see that the longer taper lengths have a linearly increasing loss, while the shortest 50 $\mu$m length has a higher loss, due to mode mixing. We simulate the loss due to light leaking through the silicon handle via a mode solver detailed in Sec.~\ref{sec:siliconloss} to get an $\alpha_\text{sim} = 0.2$ dB/mm, plotted as a dashed blue line in Fig~\ref{fig:fig4}(a), showing close agreement with total loss from FDTD simulations. This implies that theoretically the dominant loss source for tapers longer than 250 $\mu$m is through the silicon handle for 3 $\mu$m BOX. However, this simulated loss is 8x lower than the the measured loss. We attribute the excess 1.4 dB/mm loss to roughness-induced sidewall scattering into radiation or high order oxide modes, which is not included in the simulations. Understanding the dependence of this excess scattering loss on BOX thickness and slab width is outside the scope of this study.

The same method was applied to all slab tip widths for both 3 $\mu$m and 4.7 $\mu$m BOX, plotted in Fig~\ref{fig:fig4}(b). The error in fitting the propagation loss on the measured data was determined via the parametric bootstrap method. We see that both simulations and measurements show a larger propagation loss for 3 $\mu$m BOX compared to 4.7 $\mu$m BOX, which is expected as the thinner BOX likely has more leakage loss through the substrate. 

We determine the excess loss of the taper due to scattering by subtracting the simulated loss from the fitted propagation loss, plotted in Fig~\ref{fig:fig4}(c). This yields the excess propagation loss, which we attribute to scattering loss into radiation or high order oxide modes. There seems to be a slight width dependence of this scattering loss and a strong BOX thickness dependence too. Overall, the excess taper loss from our fabrication ranges from 0.3 - 1 dB/mm, depending on BOX thickness, so the total taper loss can be quite small for our taper lengths around 0.1 mm.

\section{Discussion}
\label{sec:sec5}
Here, we show ultra-high efficiency fiber-chip coupling with a standard bilayer taper combined with a deep silicon dioxide etch for a range of designs. Simply by etching the oxide down to the silicon handle, we are able to fabricate low-loss mode converters with a standard silicon dioxide cladding without complex silicon substrate removal~\cite{liu2022ultrabroadband,Chen2024}. The embedded racetrack measurements were essential for discovering the proper design space and fabrication process to lower mode converter loss. 

The best width is found to be $W = 0.3\ \mu$m across both chips, for which the total loss (0.4-0.5 dB) is dominated by the facet loss (0.3 dB). The mode converter loss is around 0.1-0.2 dB, and a slab taper length of $L = 50\ \mu$m is sufficiently long to achieve high fiber-chip coupling. Longer taper lengths add unnecessary propagation loss, especially for the 3 $\mu$m BOX sample. 

Ultimately, with suitable anti-reflection coating on the facet, the limit to edge coupler efficiency is set by the mode overlap with a gaussian beam in free-space (or a Bessel function for a step index circular fiber), which is found to be around 0.2 dB (95\%). An improved fabrication flow (for instance a smoother oxide etch process) may be able to reduce the on-chip loss and approach this limit. The discrete height step in bilayer tapers affects TM modes disproportionately, leading to a non-negligible polarization dependent loss. We measure transmission of a TM-polarized mode through our chip to get a coupling loss as low as 0.8 dB per facet, and we perform resonant loss measurements to experimentally verify that the ridge-slab mismatch causes 0.5 dB extra loss for TM, Sec~\ref{sec:TM}. Note, however, that many applications in X-cut TFLN - such as those which utilize electro-optic or nonlinear-optic effects - often rely exclusively on the fundamental TE mode and wouldn't be affected by increased loss for TM modes. Future improvements may include a gentler HSQ development process to get narrower ridge tips without delamination, or even gray-scale lithography. 

We show that separating out the mode converter loss from overall edge coupler loss allows for a systematic optimization over the large design space and a much faster design-measurement feedback loop. Resonant measurements were performed across the whole design of experiments (DOE) with grating couplers, removing the need for dicing, which can be a common bottleneck. This method of embedding components within resonators allowed for state-of-the-art fiber-chip coupling and can be applied to many components across different photonic integrated circuit platforms~\cite{qi2025low, Jones:15}.

\begin{acknowledgments}
The authors would like to thank Linus Woodard, Jason F. Herrmann, Hongyan Mei, Nancy Ammar, and Ali Khalatpour for their helpful discussions and advice. The authors wish to thank NTT Research for their financial and technical support. This work was supported by the U.S. government through the Defense Advanced Research Projects Agency (DARPA) INSPIRED program, the National Science Foundation NSF-SNSF MOLINO project No. ECCS-2402483, and the US Department of Energy through grant no. DE-AC02-76SF00515 and via the Q-NEXT Center.
Device fabrication was performed at the Stanford Nano Shared Facilities (SNSF) and the Stanford Nanofabrication Facility (SNF), supported by NSF award ECCS-2026822.
L.Q. acknowledges support from the Shoucheng Zhang Graduate Fellowship Program. This material is based upon work supported by the National Science Foundation Graduate Research Fellowship Program under Grant No. DGE-1656518. D.D. acknowledges support from the NSF GRFP (No. DGE-1656518).
\end{acknowledgments}

\section*{Disclosures}
A.-H.S.N. is a co-founder and scientific advisor to Ely Technologies. 

\textit{AI disclosure.} The authors used Claude (Opus 5.5, Anthropic) to assist in writing Python and MATLAB scripts for numerical simulations (eigenmode, FDTD, and coupled-mode theory), data processing, curve fitting, and plotting. The AI tool was not used to generate or modify experimental data, or to produce scientific claims or conclusions. All scripts were reviewed and their outputs verified by the authors, who take full responsibility for the content of this work.

\clearpage
\onecolumngrid
\section*{Supplemental Information}

\section{Simulation of Silicon Loss} \label{sec:siliconloss}
We use a Finite Difference Eigenmode solver to find the TE00 cross-section along our geometry. We place a perfectly matched layer (PML) around the structure and include the silicon handle underneath our mode converter. The eigenmode has a complex effective index, from which we can calculate the propagation loss for that specific crossection as $\alpha_\text{sim} = -20 \log_{10}(e) k_0 \text{Im}(n_\text{eff})$, where $k_0 = 2\pi/\lambda_0$. 

\begin{figure}[h!]
\centering
\includegraphics[width=0.6\linewidth]{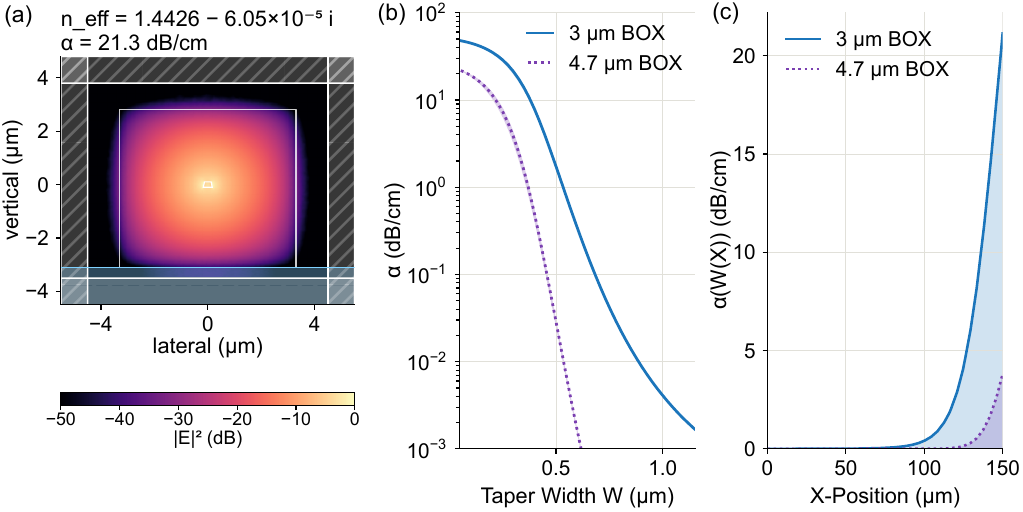}
\caption{Mode solver simulation to determine propagation loss due to silicon substrate.}
\label{fig:SI_siliconloss}
\end{figure}

For the 3 $\mu$m BOX, $W = 0.3\ \mu$m, $\text{CLDW} = 6\ \mu$m cross-section in Fig~\ref{fig:SI_siliconloss}(a), $n_\text{eff} = 1.4426 - 6.05 \times 10^{-5}i$ which gives a power loss coefficient of $\alpha = 21.3$ dB/cm. The propagation loss of the slab taper cross-sections depend on width, and we repeat this simulation across the width tapers and for the 3 $\mu$m and 4.7 $\mu$m BOX, plotted in Fig~\ref{fig:SI_siliconloss}(b). Since the slab tapers linearly vary along the length, we can plot $\alpha_\text{sim}(W(x))$ in Fig~\ref{fig:SI_siliconloss}(c). Then to report the average propagation loss for each width in the main text, Fig~\ref{fig:fig4}(b), we integrate the loss along the length and divide by the total length $\langle\alpha_\text{sim}\rangle = 1/L \int_0^L dx\ \alpha_\text{sim}(W(x))$.

\section{Simulation of Fiber-Chip Coupling}
\label{sec:sims}
\begin{figure}[h!]
\centering
\includegraphics[width=0.6\linewidth]{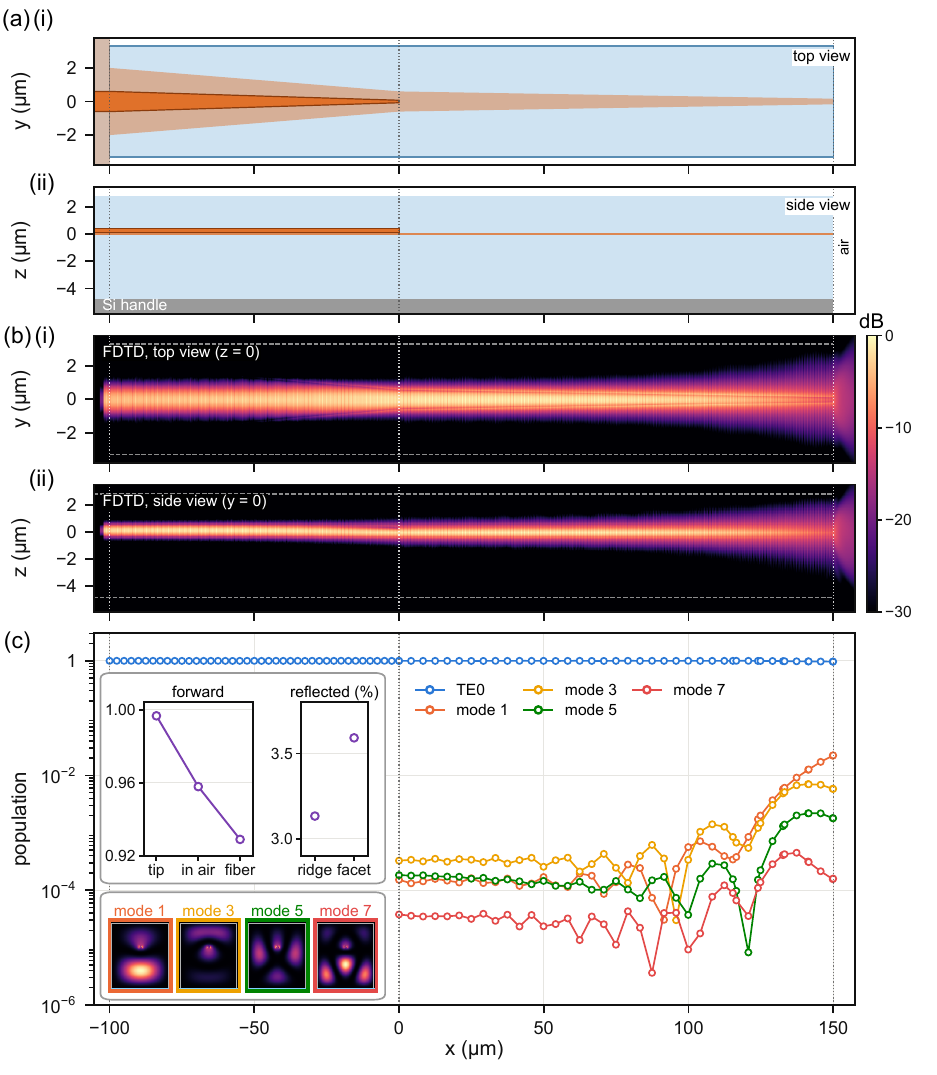}
\caption{FDTD of edge coupler. (a) Geometry setup (i) top view (ii) side view. (b) Simulated fields (i) top view (ii) side view. (c) Mode populations along the taper.}
\label{fig:SI_B36}
\end{figure}

We use Tidy3D to simulate the taper structure of {$W = 0.3$, $L = 150$, $\text{CLDW} = 7$, and $\text{BOX} = 4.7$ $\mu$m}. The top view and side view of the geometry is shown in Fig~\ref{fig:SI_B36}(a)(i) and (ii). The field intensity of these two views are plotted in Fig~\ref{fig:SI_B36}(b)(i) and (ii). In Fig~\ref{fig:SI_B36}(c), the FDTD field is projected onto the eigenmodes at those slices, to determine the mode population as light leaves the edge of the chip. We launch a TE00 source in the waveguide at $x = -100\ \mu$m. Where the ridge taper ends, there is mixing into 4 higher order modes due to this abrupt transition -- these modes are labeled and plotted in the inset of Fig~\ref{fig:SI_B36}(c). At the facet, we see a drop in power of 3.6\% due to fresnel reflection. Then there is another 4\% loss from mode coupling into a 4 $\mu$m spot size fiber.

\section{Drawn vs Fabricated Geometry} \label{sec:SEM}
\begin{figure}[h!]
\centering
\includegraphics[width=0.6\linewidth]{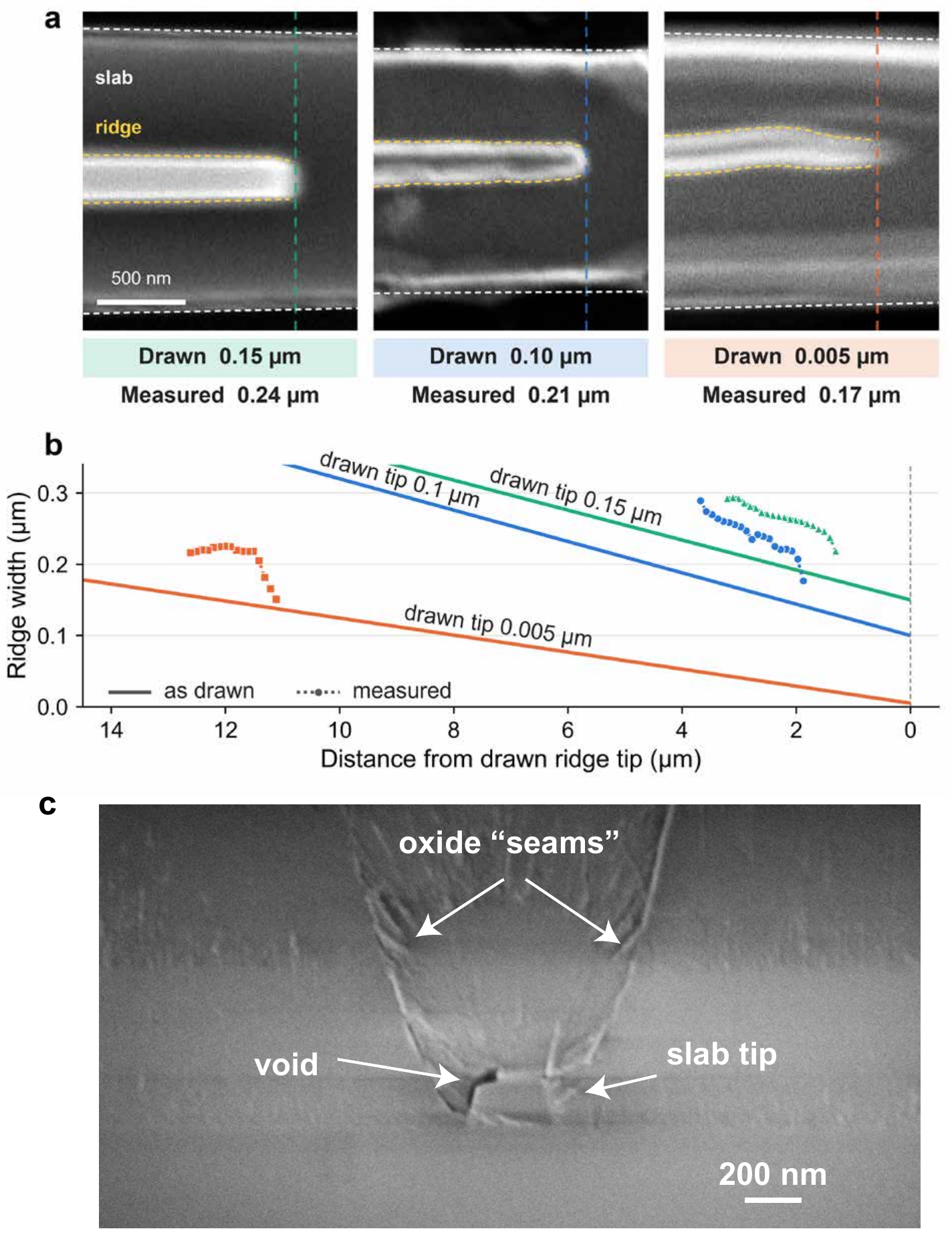}
\caption{SEM images of the ridge taper tip and LN taper tip. (a) Above view of the ridge taper tip for three different drawn tip widths. (b) The extract fabricated profile compared against the drawn profile from the SEM images. (c) A cross-sectional view of the slab taper tip at the facet after stealth dicing.}
\label{fig:SI_SEMimages}
\end{figure}

The drawn ridge tip width is very narrow, and this critical dimension will often have a bias due to lithography. From SEM images in Fig.~\ref{fig:SI_SEMimages}(a), we see that the fabricated width is always larger than the drawn width, as expected. The SEM images of the 0.1 $\mu$m and $0.005\ \mu$m drawn samples were taken after full fabrication and measurement, and thus required an RIE etch to remove the oxide overcladding for a cleaner image. Therefore the roughness of the ridge tip is likely due to this oxide clad etch, and low-loss ridge tips should look more like the 0.15 $\mu$m drawn sample. Furthermore, there was drift in the SEM image of the $0.005\ \mu$m sample due to charging, and the actual fabricated tip may not be as wavy.

The drawn profiles of the ridge tip is shown as solid lines in Fig.~\ref{fig:SI_SEMimages}(b). The measured lines are taken at various points along the SEM image. We can see that a narrower drawn tip does in fact lead to a narrower fabricated tip. The end position of the tip along the taper often ends before the drawn design, likely due to mask delamination as the width narrows below 0.17 $\mu$m. 

A zoomed in SEM image of the end facet for the optimal design is shown in Fig.~\ref{fig:SI_SEMimages}(c). We can see the LN slab taper tip dimensions and sidewall angle. Interestingly, there seems to be an air void around it and some seams that form from the bottom corners of the taper tip that arises from HDPCVD growth of the oxide overclad. The added loss of these effects is not well quantized in this study, but is estimated to be small.

\section{Optimal Linear Ridge Taper}
\label{sec:QT09B}

\begin{figure}[h!]
\centering
\includegraphics[width=0.6\linewidth]{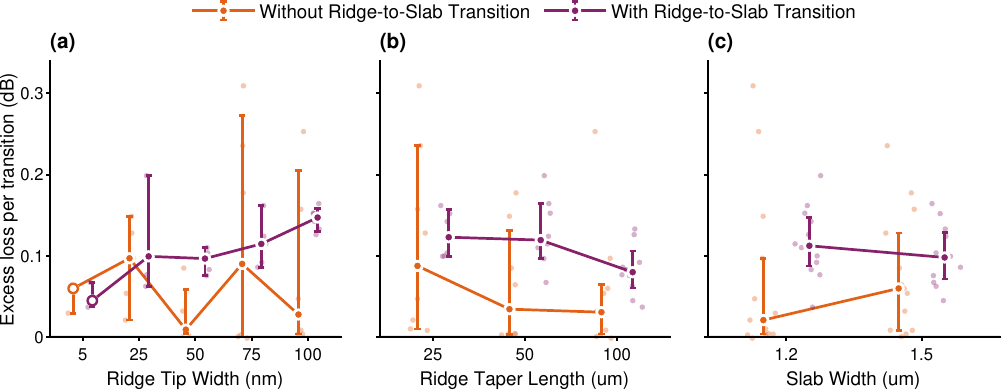}
\caption{Added loss for various parameters of the ridge tapers. TE00 mode.}
\label{fig:SI_fig2}
\end{figure}

We made a separate test chip that swept racetracks with embedded tapers to figure out the best ridge taper design, full DOE sweep in Fig~\ref{fig:QTChipMap}(b). The measured losses are shown in Fig.~\ref{fig:SI_fig2}. For each design, there was a slab length of 0 and 5 $\mu$m. The 0 $\mu$m slab length means the mode does not actually have a chance to drop into the slab, so all of the loss is purely from the ridge taper itself; this is labeled as ``Without Ridge-to-Slab Transition''. The 5 $\mu$m slab length actually allows the mode to drop into the slab, and thus we would be measuring this transition loss as well, labeled as ``With Ridge-to-Slab Transition'' in Fig.~\ref{fig:SI_fig2}. Our results show that the parameters with the lowest loss for both situations is a length of {100 $\mu$m}, ridge tip of {0.005 $\mu$m}, and a slab width of {1.2 $\mu$m} at the transition.

\section{UHNA Fiber Transmission Measurements}
\label{sec:si-UHNA}
\begin{figure}[h!]
\centering
\includegraphics[width=0.6\linewidth]{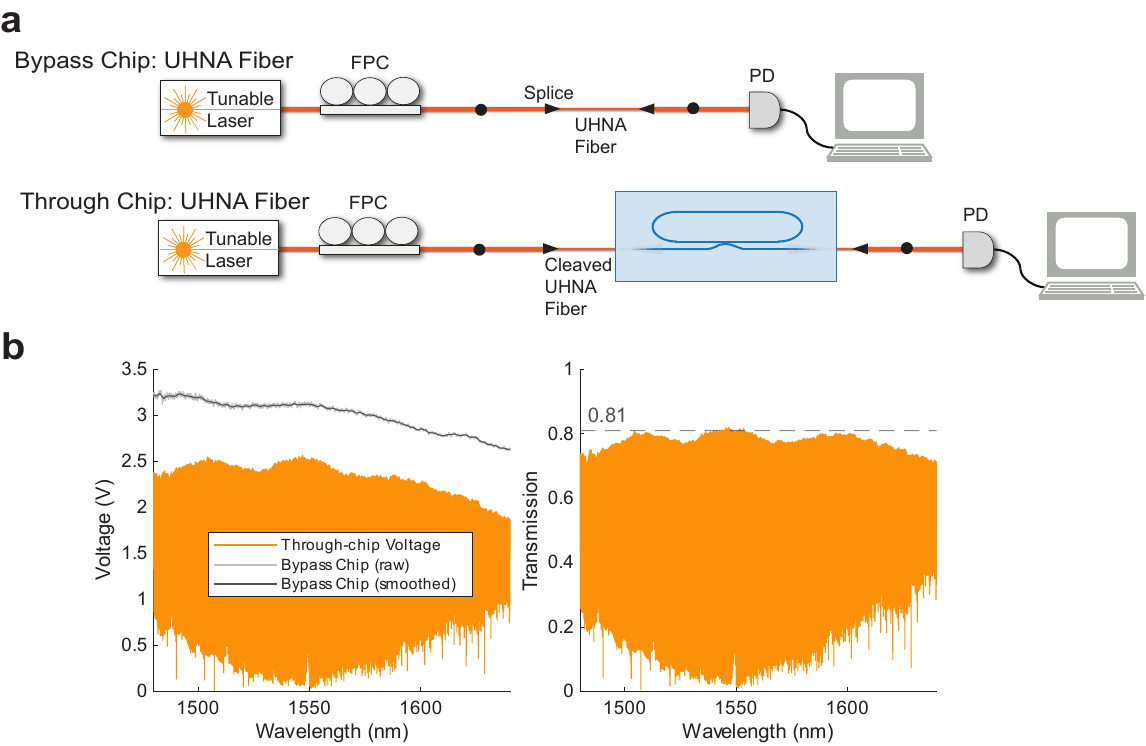}
\caption{UHNA Fiber-chip Transmission Measurement. (a) UHNA Transmission Measurement setup: bypass-chip and through-chip configurations. Note that the dips down to near zero in the through-chip configuration comes from the near-critically coupled racetrack resonator on the chip, used in other measurements to calibrate waveguide propagation loss. (b) Transmission spectrum for the same device of Fig. \ref{fig:fig2}, but measured with UHNA-3 fiber rather than lensed fiber. }
\label{fig:SI_fig_UHNA}
\end{figure}

In this section, we validate the fiber-chip coupling loss measurements discussed in section \ref{sec:sec3} by performing additional, self-calibrated measurements with UHNA fiber that remove the effects of the additional FC/APC connection and fiber present in that measurement with lensed fibers. As shown in Fig. \ref{fig:SI_fig_UHNA}a, we splice UHNA-3 fiber between two SMF-28 fibers and measure the laser transmission through the entire setup, without the chip. Next, we cleave the UHNA fiber in half and align each end to the end facets of the chip, and again measure laser transmission now including the chip. We isolate the chip’s transmission by dividing the through-chip measurement by the (smoothed) bypass-chip measurement.

The transmission spectrum is shown in Fig. \ref{fig:SI_fig_UHNA}b. 
The cleaved facets of the UHNA fiber, pressed against the similar-index edge coupler, should reduce reflections, but there are still background Fabry--P\'{e}rot ripples. We find that the UHNA fiber exhibits strong wavelength-dependent polarization rotation, possibly due to splicing to SMF-28 fiber or bends in the fiber. At the optimally-aligned polarization, we directly measure over 81$\%$ (0.92 dB loss) fiber-chip-fiber transmission which, after accounting for waveguide propagation loss (0.17 dB), yields a per-facet coupling efficiency of 92$\%$ (0.38 dB), in excellent agreement with the 0.4 dB lensed fiber transmission estimates of section \ref{sec:sec3}. This independent transmission measurement, self-calibrated to directly measure the transmission through the chip and nothing else, serves to validate the high coupling-efficiency estimates.  

\begin{figure}[h!]
\centering
\includegraphics[width=0.6\linewidth]{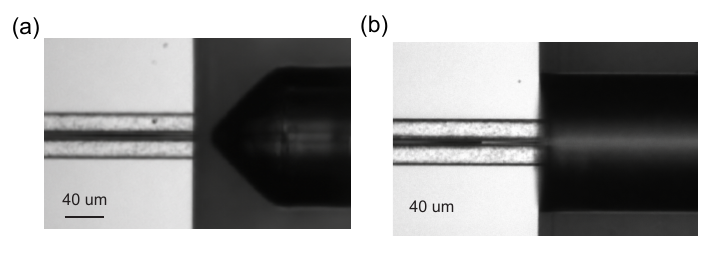}
\caption{Fiber-chip coupling images. (a) 4 $\mu$m $1/e^2$ spot size diameter antireflection coated lensed fiber from OZ Optics (b) UHNA-3 cleaved fiber}
\label{fig:SI_microscope}
\end{figure}

\section{Fiber Alignment Tolerance}
\label{sec:si-alignment_tolerance}
\begin{figure}[h!]
\centering
\includegraphics[width=0.6\linewidth]{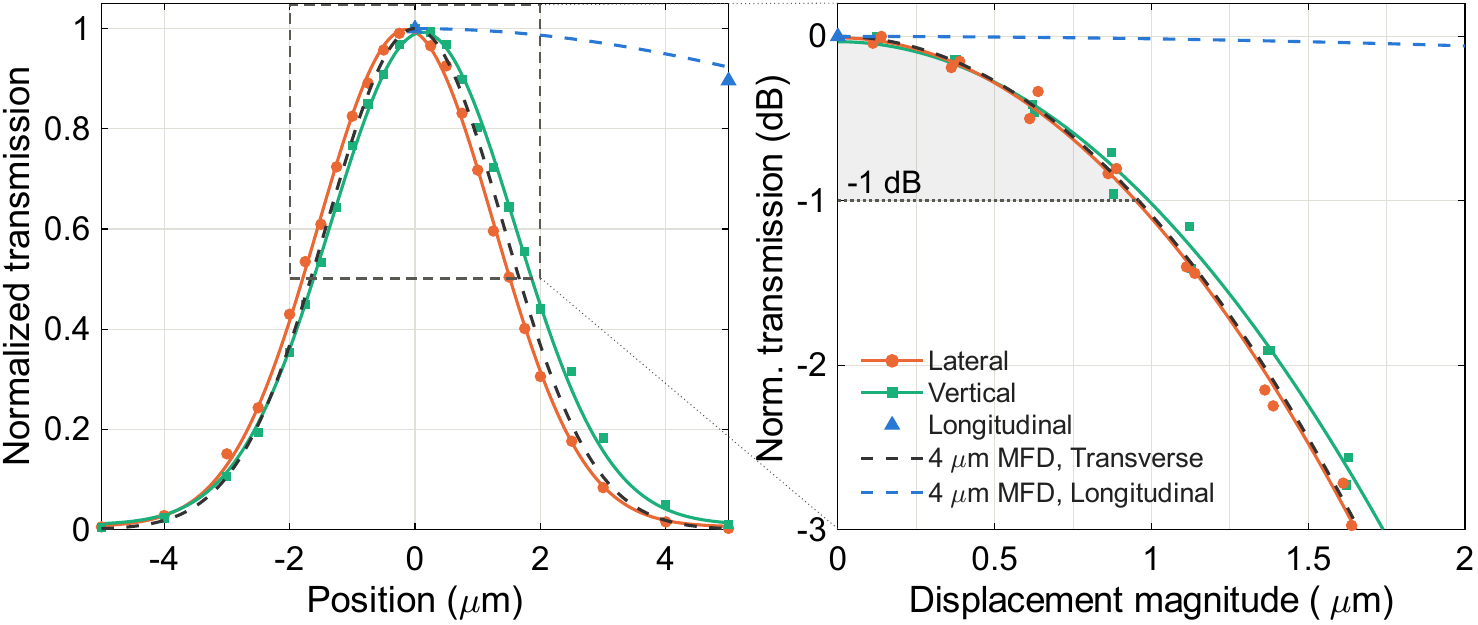}
\caption{Fiber-to-chip alignment tolerance. Transmission through the same device measured in Fig.\ref{fig:fig2} as the output (right) fiber is displaced from optimal alignment, normalized to the maximum measured transmission. (a) Normalized transmission vs. fiber position along the lateral and vertical directions, taken as 1D cuts through the peak of a 2D facet scan. Also shown is the longitudinal direction, from the peak transmission of facet scans at two fiber–facet separations. Solid curves are 1D Gaussian fits to the lateral ($\sigma$ = 1.40 µm) and vertical ($\sigma$ = 1.48 µm) cuts of data. Dashed curves are the simulated transmission of the cuts for an ideal 4 um MFD Gaussian beam. The dashed box marks the region shown in (b). (b) Zoomed-in plot of the data in (a), reported in decibels, and plotted versus the absolute value of the displacement, with both sides of each cut overlaid. Shaded regions mark where each fit stays within 1 dB of its peak.  }
\label{fig:SI_fig_alignment}
\end{figure}

Alignment tolerance is an important specification for edge couplers, since it sets constraints on fiber precision in packaging.
Figure \ref{fig:SI_fig_alignment} plots the change in coupling efficiency as lensed fiber position is moved relative to the edge coupler. The 1 dB tolerance is about $\pm1$ µm both laterally (1-dB full width 1.9 µm) and vertically (2.0 µm).
Moving the fiber 5 µm away from the facet reduces coupling by less than 0.5 dB. 

\section{TM results} \label{sec:TM}
\subsection{Ridge-slab transition}
\begin{figure}[h!]
\centering
\includegraphics[width=0.6\linewidth]{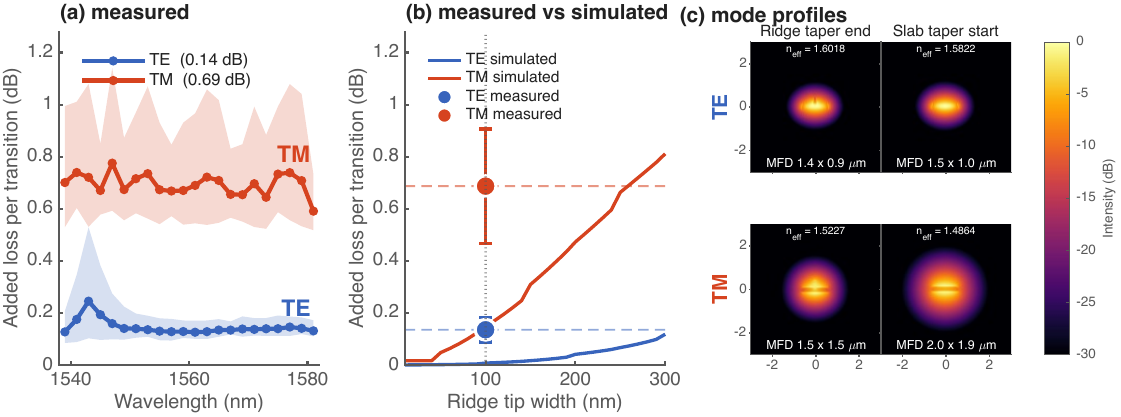}
\caption{Ridge to slab transition measurements and simulations for TE00 and TM00 modes.}
\label{fig:SI_fig6}
\end{figure}

The ridge-to-slab transition loss for TM modes is 0.5 dB higher than for TE as seen by Q measurements on racetracks with embedded slab tapers. The simulated mode overlap loss is much higher for TM modes as a function of ridge tip width, Fig~\ref{fig:SI_fig6}(b). This is explained by the mode profiles in Fig~\ref{fig:SI_fig6}(c), where the TM modes expand much more when the ridge disappears. This discontinuity is believed to cause the polarization dependent loss mentioned in the main text.

\subsection{Fiber-chip coupling efficiency}
\begin{figure}[h!]
\centering
\includegraphics[width=0.6\linewidth]{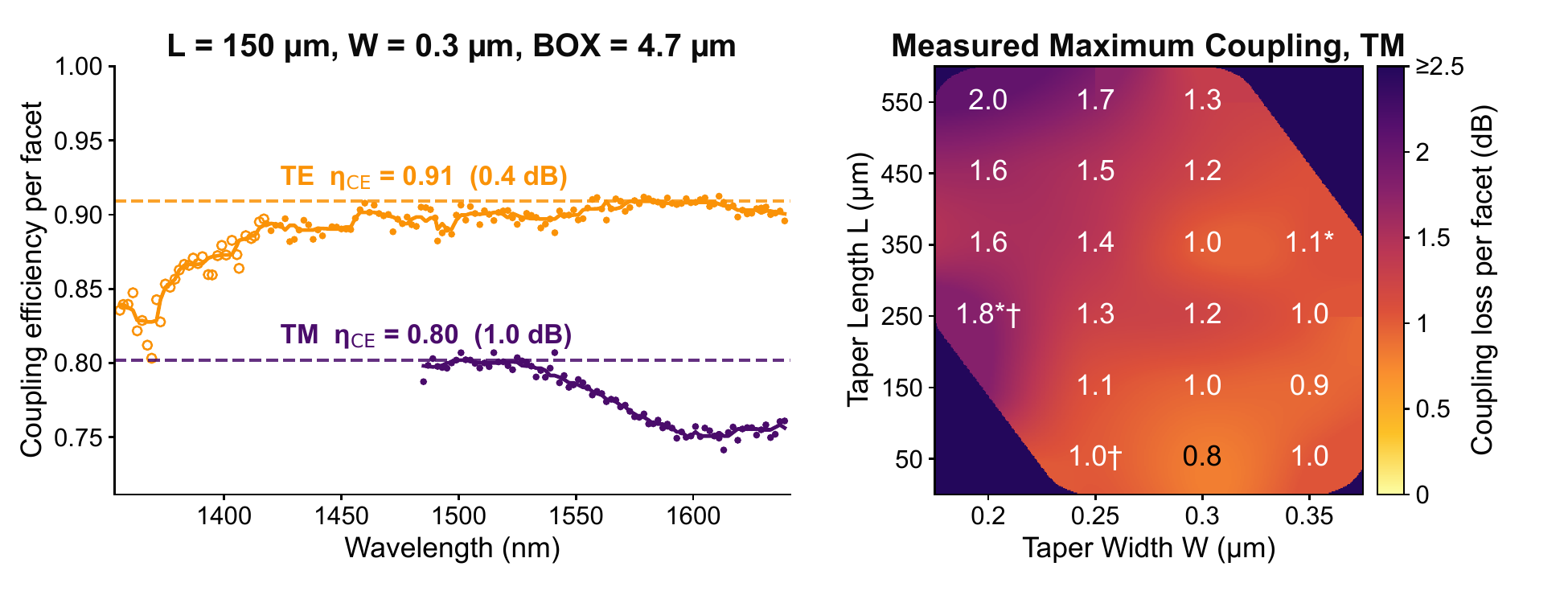}
\caption{TM fiber-chip coupling.}
\label{fig:SI_TM}
\end{figure}

The ridge-to-slab mode mismatch affects the TM modes more, as this polarization is more sensitive to any changes in the vertical direction. Due to the increased propagation loss, the best coupling efficiency for TM was achieved for short taper lengths. Fig~\ref{fig:SI_TM}(a) shows the TM fiber-chip coupling along with the TE coupling through the same device, achieving a maximum TM coupling efficiency of 1 dB. A shorter device with the same width achieved even lower loss of 0.8 dB, shown by the transmission measurement across multiple devices in Fig~\ref{fig:SI_TM}(b).

\section{Derivation of the Transmission Fitting Model}
\label{sec:si-transmission}

In this section we derive, from first principles, the end-to-end power
transmission $T$ through the photonic chip. The chip is treated as a
low-finesse Fabry--P\'{e}rot (FP) cavity formed by its two end facets:
light makes a single forward pass through the waveguide, but the residual
Fresnel reflection at each facet returns a fraction of the field for
additional round trips, and all of these partial waves interfere
coherently at the output.

\begin{figure}[h!]
\centering
\includegraphics[width=0.6\linewidth]{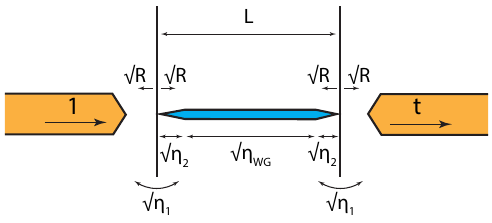}
\caption{Diagram for the transmission model.}
\label{fig:SI_fig4}
\end{figure}

\subsection{Definitions and Loss Budget}
\label{ssec:si-definitions}

We track the \emph{field} (amplitude) as it propagates from the input
fiber, through the chip, and into the output fiber. Each incoherent loss
mechanism is written as a power efficiency $\eta \in [0,1]$, so that the
corresponding amplitude factor is $\sqrt{\eta}$. The quantities entering
the derivation are:

\begin{itemize}
  \item $R$ --- the \emph{power} reflectivity of a single chip facet. For
        an uncoated facet this is approximately equal to the Fresnel value
        $R = \left( \frac{n_{\mathrm{eff}} - n_{0}}{n_{\mathrm{eff}} + n_{0}} \right)^{2}$,
        with $n_{0}$ the refractive index of the input medium. The
        associated amplitude transmission and reflection coefficients are
        $\sqrt{1-R}$ and $\sqrt{R}$, respectively. Both facets are assumed
        identical.
  \item $\eta_{1}$ --- the mode-matching (overlap) efficiency between the
        incident free-space/fiber mode and the facet mode. This accounts
        for spot-size and numerical-aperture mismatch external to the chip.
  \item $\eta_{2}$ --- the facet-to-waveguide transition efficiency,
        i.e.\ the on-chip mode conversion from the facet mode into the
        guided mode (for example, the efficiency of an inverse-taper edge
        coupler, or one minus its intrinsic loss).
  \item $\eta_{\mathrm{WG}}$ --- the single-pass power transmission of
        the waveguide of length $L$ across the chip,
        $\eta_{\mathrm{WG}} = e^{-\alpha L}$, with $\alpha$ the power
        propagation loss coefficient.
  \item $\phi = \beta L = \dfrac{2\pi n_{\mathrm{eff}} L}{\lambda}$ ---
        the single-pass propagation phase, with $\beta$ the guided
        propagation constant and $n_{\mathrm{eff}}$ the effective index.
\end{itemize}

By reciprocity, the same factors apply on the output side, in reverse
order. It is convenient to group the two purely coupling-related terms
together with the facet transmission and define the single-facet
\emph{edge-coupling efficiency}
\begin{equation}
  \boxed{\;\eta_{\mathrm{EC}} \;\equiv\; (1-R)\,\eta_{1}\,\eta_{2}\;}
  \label{eq:si-etaEC}
\end{equation}
which is the quantity extracted from experiment and quoted in the main
text.

\subsection{Amplitude Transmission: Summing the Partial Waves}
\label{ssec:si-amplitude}

Consider a unit-amplitude field incident on the input facet. The
\emph{direct} path --- one transmission through facet~1, one pass through
the waveguide, one transmission through facet~2 --- accumulates the
amplitude factors
\begin{align*}
  t_{0}
  \;&=\;
  \underbrace{\sqrt{1-R}\,\sqrt{\eta_{1}}\,\sqrt{\eta_{2}}}_{\text{in-coupling}}
  \;\underbrace{\sqrt{\eta_{\mathrm{WG}}}\;e^{i\phi}}_{\text{propagation}}
  \;\underbrace{\sqrt{\eta_{2}}\,\sqrt{\eta_{1}}\,\sqrt{1-R}}_{\text{out-coupling}} \\
  \;&=\; 
  (1-R)\,\eta_{1}\,\eta_{2}\,\sqrt{\eta_{\mathrm{WG}}}\;e^{i\phi}.
\end{align*}
A field that is not transmitted at facet~2 is instead reflected with
amplitude $\sqrt{R}$, propagates backwards to facet~1, reflects again with
amplitude $\sqrt{R}$, and makes a further forward pass before it can again
attempt to exit. Each such round trip therefore multiplies the amplitude by
\begin{align*}
  \sqrt{R}\,\sqrt{\eta_{2}}\,\sqrt{\eta_{\mathrm{WG}}}\,\sqrt{\eta_{2}}
  \;\times\;
  \sqrt{R}\,\sqrt{\eta_{2}}\,\sqrt{\eta_{\mathrm{WG}}}\,\sqrt{\eta_{2}}
  \;\,e^{i2\phi}
  \;&=\;
  B\,e^{i2\phi},
  \\
  B \;\equiv\; R\,\eta_{2}^{2}\,\eta_{\mathrm{WG}}
\end{align*}
where the phase $e^{i2\phi}$ is that of the two additional single-pass
traversals. Note that $\eta_{1}$ does \emph{not} appear above: the circulating field never leaves the chip, so it
never incurs the external mode-matching penalty. The mode-conversion
factor $\eta_{2}$, by contrast, appears twice per round trip (once at each
facet).

The total transmitted amplitude is the coherent sum over all numbers of
round trips,
\begin{align}
  t
  &= t_0
     \Bigl(
       1
       + B\,e^{i2\phi}
       + B^{2}e^{i4\phi}
       + \cdots
     \Bigr) \nonumber \\[4pt]
  &= t_{0} \sum_{m=0}^{\infty} \bigl(B\,e^{i2\phi}\bigr)^{m}.
  \label{eq:si-series}
\end{align}
Because the round trip field transmission $B = R\,\eta_{2}^{2}\,\eta_{\mathrm{WG}} < 1$ for any passive
device, the geometric series converges and can be summed in closed
form:
\begin{equation}
  t
  \;=\;
  \frac{(1-R)\,\eta_{1}\,\eta_{2}\,\sqrt{\eta_{\mathrm{WG}}}\;e^{i\phi}}
       {1 - B\,e^{i2\phi}}
  \;=\;
  \frac{\eta_{\mathrm{EC}}\,\sqrt{\eta_{\mathrm{WG}}}\;e^{i\phi}}
       {1 - B\,e^{i2\phi}} .
  \label{eq:si-t}
\end{equation}

\subsection{Power transmission}
\label{ssec:si-power}

The measured quantity is the power transmission $T = |t|^{2}$. Writing
$B e^{i2\phi} = B\cos 2\phi + i B \sin 2\phi$, the denominator of
~\eqref{eq:si-t} has modulus squared
\begin{equation}
  \bigl|1 - B e^{i2\phi}\bigr|^{2}
  = \bigl(1 - B\cos 2\phi\bigr)^{2} + \bigl(B \sin 2\phi\bigr)^{2}
  = 1 + B^{2} - 2B\cos 2\phi ,
  \label{eq:si-denom}
\end{equation}
where the cross terms have been combined using
$\cos^{2}2\phi + \sin^{2}2\phi = 1$. The numerator contributes
$|e^{i\phi}|^{2} = 1$, so
\begin{equation}
  T = |t|^{2}
  = \eta_{\mathrm{EC}}^{2}\,\eta_{\mathrm{WG}}
    \left[
      \frac{1}{1 + B^{2} - 2B\cos 2\phi}
    \right].
  \label{eq:si-T-compact}
\end{equation}
Substituting $B = R\,\eta_{2}^{2}\,\eta_{\mathrm{WG}}$ gives the final
result in terms of the physical parameters:
\begin{align}
  \boxed{\;
  T
  \;=\;
  \eta_{\mathrm{EC}}^{2}\,\eta_{\mathrm{WG}}
  \left[
    \frac{1}
         {1
          + R^{2}\eta_{2}^{4}\eta_{\mathrm{WG}}^{2}
          - 2R\,\eta_{2}^{2}\eta_{\mathrm{WG}}\cos 2\phi}
  \right]}
  \label{eq:si-T-final}
  \\
  \boxed{
  \eta_{\mathrm{EC}} \equiv (1-R)\,\eta_{1}\,\eta_{2}.
  \;}
\end{align}

\subsection{Assumptions}
\label{ssec:si-assumptions}

The derivation above assumes that (i) the two facets are nominally
identical, so that a single $R$, $\eta_{1}$ and $\eta_{2}$ describe both
ends; (ii) the circulating field
remains in one spatial mode and the round-trip factor is a scalar;
(iii) for this low finesse case, the coherence length of the source exceeds the round-trip length
$2n_{g}L$, so that the partial waves in ~\eqref{eq:si-series} add in
amplitude rather than in power (the opposite limit is treated above);
and (iv) the propagation loss is linear, so that $\eta_{\mathrm{WG}}$ is
power-independent. Departures from (i) are accommodated by replacing
$\eta_{\mathrm{EC}}^{2} \to \eta_{\mathrm{EC}}^{\mathrm{in}}
\eta_{\mathrm{EC}}^{\mathrm{out}}$ and
$B \to \sqrt{R_{1}R_{2}}\,\eta_{2}^{\mathrm{in}}\eta_{2}^{\mathrm{out}}
\eta_{\mathrm{WG}}$, which leaves the functional form of~\eqref{eq:si-T-final} unchanged.

\section{Full Design of Experiment Sweep Results}
\label{sec:fullDOE}
\begin{figure*}[t]
\centering
\includegraphics[width=\linewidth]{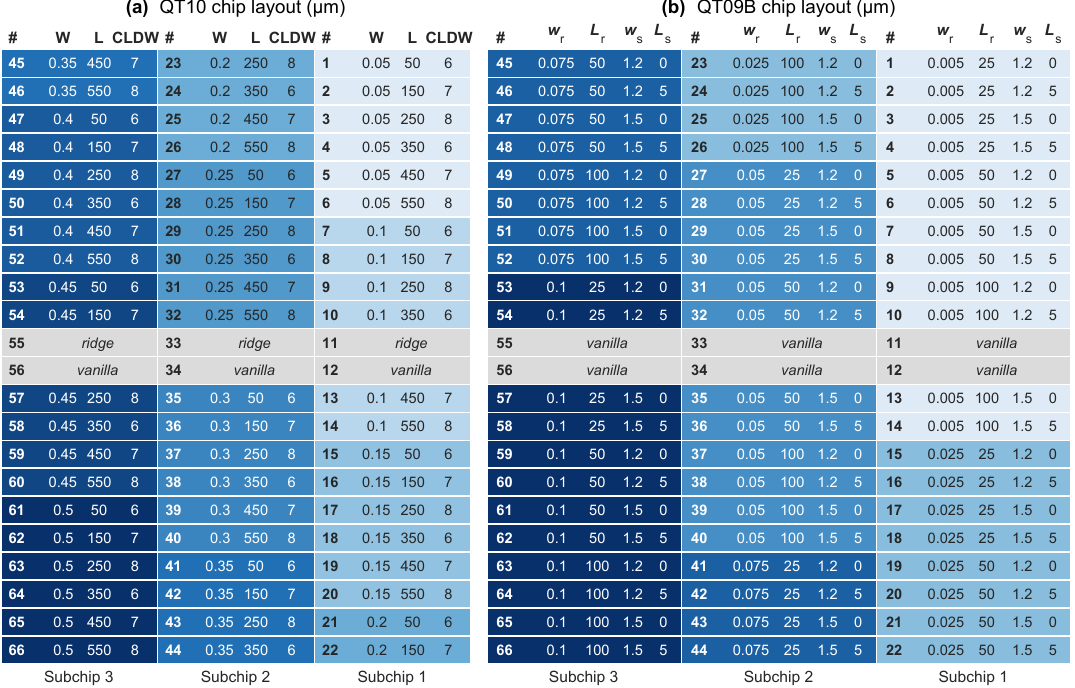}
\caption{QT10 and QT09B Chip Map.}
\label{fig:QTChipMap}
\end{figure*}

Each 12x14\ mm chip was diced into three horizontal subchips, each of which contained 22 racetrack resonators with intracavity bilayer tapers for a total of 66 per main chip. The swept parameters are listed in Fig~\ref{fig:QTChipMap}(a).

\begin{figure*}[t]
\centering
\includegraphics[width=\linewidth,height=0.85\textheight,keepaspectratio]{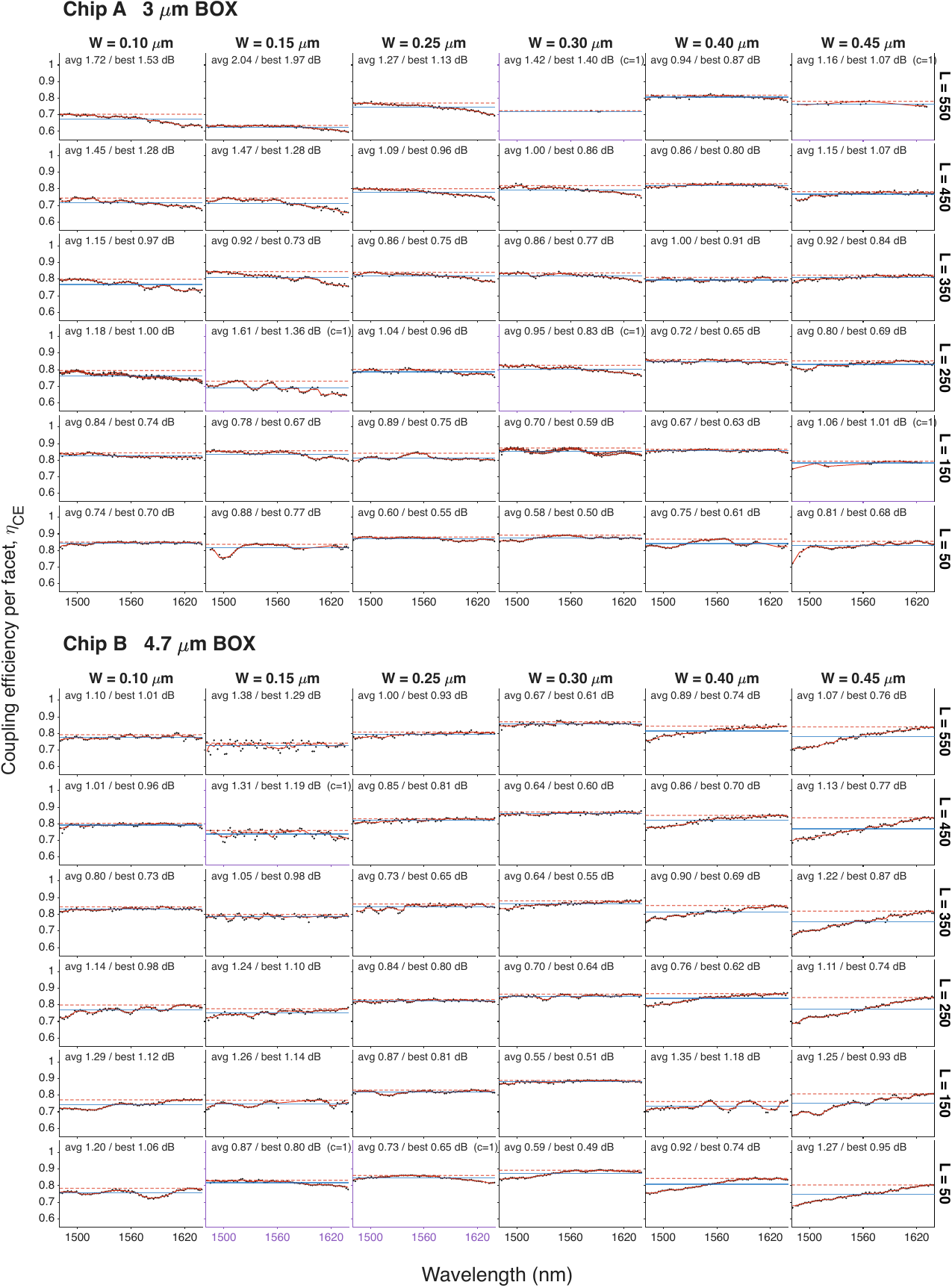}
\caption{Full edge coupler efficiency across the entire DOE. Purple axes indicate that device had no measurable racetrack modes for propagation, and thus $\eta_{WG}$ was assumed to be 1 for a conservative estimate of edge coupler efficiency.}
\label{fig:SI_fig3}
\end{figure*}

We perform the same fitting method to extract coupling efficiency in the main text~\eqref{eq:EC} across the entire DOE for the two chips, shown in Fig~\ref{fig:SI_fig3}. 

\begin{figure*}[t]
\centering
\includegraphics[width=\linewidth]{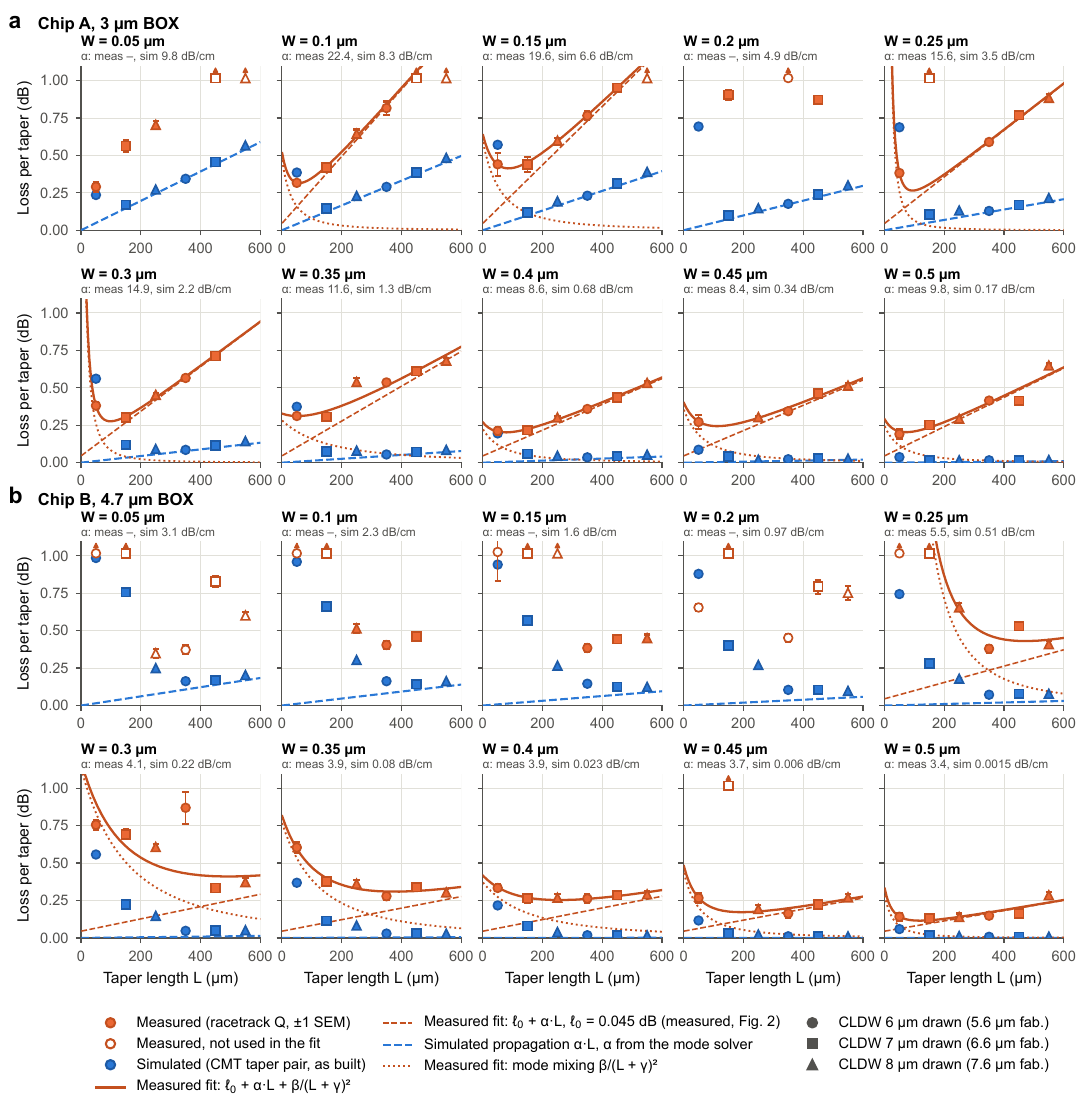}
\caption{Measurement and simulations of taper-down taper-up mode converter. Measured data via Q measurement, simulated data via coupled-mode theory. $\alpha_\text{fit}$ in dashed orange line, used in main text. $\alpha_\text{sim}$ from mode solver simulation.}
\label{fig:SI_fig8}
\end{figure*}

\end{document}